# Strategic opacity as a safeguard against gaming in AI-assisted peer review

**Ze Hong***

Department of Sociology, Faculty of Social Sciences, University of Macau, Avenida da Universidade, Taipa, Macau SAR, China

Email: zehong@um.edu.mo

*Corresponding author: Ze Hong, Department of Sociology, Faculty of Social Sciences, University of Macau, Avenida da Universidade, Taipa, Macau SAR, China. Email: zehong@um.edu.mo

# Abstract

**Background:** As submission volumes overwhelm human review capacity, journals and conferences are beginning to build artificial intelligence (AI) reviewers into peer review. This shift creates new opportunities for authors to manipulate evaluation. Early attention has focused on overt attacks, such as instructions concealed in manuscripts. This article examines a subtler and arguably more consequential vulnerability, which I call rehearsal: because an author can query the AI model that will evaluate a manuscript, they can revise against it until its scores rise, whether or not the science improves.

**Methods:** Drawing on theories of incentive design, strategic opacity and strategic classification, I specify the conditions under which rehearsal is profitable and assess human and AI-assisted review against them. I also synthesize recent empirical evidence on the gameability, prompt sensitivity and quality of AI-generated reviews.

**Results:** Rehearsal pays off when three conditions hold: the evaluator can be consulted before submission, its verdicts are reproducible, and its scores respond to features other than scientific merit. Human peer review fails the first two conditions largely by accident. A fixed, publicly disclosed AI reviewer satisfies all three, and recent experiments show that presentation-only revisions can raise AI review scores without changing scientific content. Publishing the exact models and prompts used in review would therefore make gaming easier. I propose strategic opacity as a design principle: drawing models and prompts at random from a diverse pool, including evaluators authors cannot query; limiting the precision of feedback; and keeping humans in the decision. Opacity neutralizes the quirks of individual evaluators but not biases they share, so it complements other efforts to improve AI reviewers.

**Conclusions:** Transparency in AI-assisted review should apply to the general procedure, which can be published and audited, rather than to the configuration applied to each manuscript. Strategic opacity offers a practical safeguard against a form of gaming (Rehearsal) that leaves no detectable trace. How much protection it provides depends on how far misalignment is shared across AI evaluators.

# 1. Background

The rapid advance of generative artificial intelligence (AI) has reshaped the landscape of academic research and writing. Most visibly, AI has improved the efficiency of research and lowered the barrier to writing in English, contributing to a sharp rise in submissions to journals and conferences (Spitzer, 2026). The Association for the Advancement of Artificial Intelligence (AAAI) received almost 29,000 submissions to its AAAI-26 main technical track, with roughly 23,000 entering review—nearly twice the number reviewed for AAAI-25 (AAAI, 2025). The International Conference on Machine Learning (ICML) 2026 received 23,918 main-track submissions after initial desk rejections and withdrawals, more than double its 2025 total (Owens, 2026). AI-assisted writing has also raised well-documented concerns about fabricated references (Walters & Wilder, 2023), plagiarism (Cotton et al., 2024), accountability for a manuscript's content (Thorp, 2023), and inconsistent disclosure requirements across publishers (Ganjavi et al., 2024).

The use of AI in peer review has drawn comparable scrutiny. Indeed, it has been described as “the elephant in the editorial room” (La Rosa & Nasser, 2026). A global survey of over 1,600 academics across 111 countries found that 53% of peer reviewers had used AI tools in their work, and among those, 59% had used AI to help write the report itself (Frontiers Media, 2025). At major AI conferences, between 6.5% and 16.9% of review text exhibited signs of substantial modification by large language models (LLMs) as early as 2024 (Liang et al., 2024), and a recent analysis by Pangram Labs estimated that roughly 21% of the 75,800 reviews submitted to the International Conference on Learning Representations (ICLR) 2026 were fully AI-generated, with more than half showing some AI involvement (Emi, 2025). This phenomenon is not confined to computer science. At *Organization Science*, a leading management journal, the journal's AI Task Force found that more than 30% of reviews showed some degree of AI use (Gartenberg et al., 2026).

Journals and conferences have begun experimenting with integrating AI-assisted review into their editorial workflow, particularly in computer science, where review capacity has been overwhelmed by submission volume. AAAI-26, for example, launched a pilot program that used LLMs in two ways: every paper entering full review received one clearly labeled AI-generated review—without scores or recommendations—as a supplement to the first-stage human reviews, and LLMs helped Senior Program Committee members summarize reviewer discussions (Ellison, 2025). Similarly, *Transactions on Machine Learning Research* (TMLR) recently introduced a single AI-generated review—focused primarily on whether a paper's claims are supported by accurate, convincing, and clear evidence—alongside its regular human reviews (CSPaper, 2026). Other fields have followed suit. The *New England Journal of Medicine* family of journals has piloted limited AI-assisted peer review with encouraging initial results (Manrai et al., 2025). Publicly available agentic review systems have also emerged, in which multiple AI agents take on distinct roles (e.g., domain specialist, editor, librarian, and fact-checker) to offer structured assistance to human reviewers (Chong, 2026).

Alongside these institutional experiments, scholars have debated the promises and perils of AI-assisted peer review. On the one hand, AI can substantially shorten authors’ waiting times, a pressing concern now that recruiting competent and willing reviewers has become increasingly difficult (Fox et al., 2017; Kovanis et al., 2016). On the other hand, critics have raised concerns about the confidentiality risks of sharing manuscripts with third-party models (Mann et al., 2025); the quality of AI-generated reviews, which tend to be generic and superficial (Moshirfar et al., 2026); their unreliability, including hallucinated claims and fabricated citations (Mishra et al., 2025); the amplification of existing biases such as institutional prestige bias (Howell et al., 2025); and the homogenization of evaluative perspectives, as AI-written reviews span a narrower range of judgments than human ones (Gartenberg et al., 2026).

In this article, I focus on one vulnerability of AI-assisted peer review that has drawn growing attention: its susceptibility to gaming by authors, who can strategically raise a manuscript's evaluation without a corresponding improvement in its scientific merit. At the crude end of the spectrum are overt adversarial attacks, such as instructions hidden in white-on-white text or in metadata that tell an AI reviewer to recommend acceptance (Lin, 2026). Such attacks plainly violate the norms of scientific integrity and are comparatively tractable: submissions can be screened automatically for injected instructions, and editors can desk-reject offending manuscripts and sanction their authors (Collu et al., 2026; Keuper, 2025). At the subtler, and in my view more consequential, end lies what I call *rehearsal*. An author who can query the AI model that will evaluate their paper can revise against it until the scores rise, whether or not the revisions improve the scientific merit of the paper. Recent experiments show that this is already feasible (Section 2).

Drawing on work on strategic opacity (Ederer et al., 2018) and incentive design (Ratliff et al., 2019), I argue that this vulnerability is a structural feature of any automated evaluator that authors can consult and predict, and that a key design principle in automated review systems should be some level of uncertainty on the author’s side regarding which evaluator will assess the manuscript, and under what instructions, so that authors cannot “rehearse” before submitting. Notably, human peer review, for all its well-known inefficiencies and problems, supplies this uncertainty almost by accident.

The rest of the article is organized as follows. I start by laying out the basic dynamics by which an institutionalized AI-assisted review system can be gamed by authors and summarizing the recent empirical evidence (Section 2). I then develop the design principle of introducing opacity into the system (e.g., randomizing evaluators and prompts) to weaken authors’ incentive to rehearse their manuscripts (Section 3). In Section 4, I address possible objections, examine alternative proposals, and suggest directions for theoretical and empirical work on the feasibility of this principle as well as the promises and perils of AI-assisted peer review more broadly. Section 5 concludes.

# 2. The rehearsal problem

Every evaluation system can, in principle, be gamed. Gaming, in the general sense used here, refers to behavior that improves an agent's measured performance without improving the underlying quantity the measure is meant to track—a dynamic captured by Goodhart’s law and Campbell’s law as well as their formal variants (Campbell, 1979; Goodhart, 1984; Manheim & Garrabrant, 2018). How far a system can be gamed depends largely on what the party being evaluated can learn about it. For rehearsal against an AI reviewer to pay off, three conditions must hold. The first two concern what the author can learn about the evaluator; the third concerns what the evaluator rewards.

- **Accessibility**. The author must be able to obtain evaluations of candidate versions of the manuscript before committing to a submission, either from the evaluator itself or from a sufficiently close proxy.
- **Reproducibility**. The evaluation obtained before submission must predict the evaluation that will be rendered at submission. If the same manuscript receives different scores on different occasions—because the evaluator is noisy, or because a different evaluator is drawn at submission time—pre-submission queries are of limited use.
- **Misalignment between score and scientific merit**. The score must respond to features of the manuscript other than its scientific merit. If the only way to raise the score were to improve the science, rehearsal would not be a problem; it would be desirable.

Human peer review fails the first two conditions. An author cannot consult the specific individuals who will review the manuscript—they are unknown, and unavailable for pre-submission consultation—so the accessibility condition fails. Even if a proxy evaluation could be obtained (e.g., from a colleague in the field), it would be a poor predictor of the judgments of the actual referees, whose assessments may vary substantially with their precise areas of expertise and, perhaps, their idiosyncratic preferences (Bornmann & Daniel, 2010; Cortes & Lawrence, 2021). The reproducibility condition thus fails as well.

Now consider a fixed, publicly available AI reviewer operating under a disclosed prompt. Such a system can satisfy all three conditions at once. If the model is available on demand, the author can query it as often as they like at negligible cost (accessibility). The same model, given the same prompt, tends to return highly correlated judgments across queries, and what sampling noise remains can be averaged out (reproducibility). And because the model’s scores respond to presentational features such as fluency, framing, and claimed novelty, which can diverge from scientific merit, the third condition holds too (misalignment).

At present, AI-generated reviews enter editorial decisions only in limited, supplementary forms, such as the unscored AI reviews used at AAAI-26 and TMLR, and many publishers prohibit the use of proprietary AI models in review on confidentiality grounds. There is as yet little evidence that authors rehearse at scale. But a growing body of work has shown that rehearsal is feasible, and that the conditions that make it profitable already hold wherever a fixed, accessible AI reviewer is used. Yang et al. (2026) show that presentation-only revisions, found through a closed-loop search against AI-reviewer feedback, achieve a 75.1% attack success rate and a mean score gain of +1.21 on a 10-point scale, and they explicitly identify “paper presentation itself as an optimization surface.” L. Li et al. (2026) find that superficial rephrasing of the abstract alone, without changing scientific content and without knowledge of the reviewing model, achieves a roughly 38% attack success rate, at a cost of about five minutes and one dollar per paper. Hatzel et al. (2026) show that iterative draft–revise workflows guided by LLM feedback raise scores for up to 35% of papers, and Baumann et al. (2026) suggest a related practice of “paper laundering,” in which automated zero-shot rewrites raise AI review scores without improving scientific substance.

Whatever its precise form, the ability to query a specific AI reviewer repeatedly and refine a manuscript against its feedback greatly expands the scope for gaming. This raises an equity concern: while crude attacks are cheap, more effective optimization may favor teams that can spend more on it (L. Li et al., 2026). More importantly, it raises a problem of scale. Even a crude query–feedback–revise–re-query loop, which demands far less computing power than a purpose-built optimization algorithm, can be automated with AI agents, so that the whole process runs with almost no human involvement.

Few commentators have questioned whether gaming poses a real threat. Page (2026) argues that reputational stakes will keep most researchers honest. On his view, anyone who tried to hack AI reviewers would be betting that the trick would not be detected and traced in their past publications over the next 5 to 20 years, and given the pace of technical progress, he concludes, “this would be a foolish gamble.” This may hold for overt manipulation such as hidden prompt injection, but this deterrence argument does not extend to rehearsal, as a rehearsed manuscript contains no trick that could later be identified. Meanwhile, the incentive to rehearse is strong. Under “publish or perish” norms, a small advantage in review can decide whether a paper is accepted, and with it the course of a career.

In a recent proposal, Baumann et al. (2026) cautioned against deploying AI in peer review without rigorous evaluation and called for greater transparency about AI deployment in the review process, arguing that institutions should “publicly release the system prompts, model versions, and integration details for any AI tools used in their review process.” The rationale is that such transparency enables independent audits, allows the research community to identify potential biases, and builds trust in the process. This call aligns with the broader push for greater transparency in AI-assisted research (Ganjavi et al., 2024; Hernandez-Boussard et al., 2025; Tang et al., 2024). Yet given the possibility of rehearsal, full disclosure of this kind leaves the review system especially exposed to gaming. A published model version and system prompt let any author reconstruct the evaluator exactly; the more fully an institution discloses its AI reviewer, the more precisely authors can optimize against it.

# 3. Strategic opacity in AI-assisted peer review

Insofar as rehearsal requires that authors be able to consult the evaluator and predict its verdict, an AI-assisted review system should be designed so that they can do neither with any precision. Following Ederer et al. (2018), I call this design principle *strategic opacity*: the withholding of the specific information that would allow an author to reconstruct the evaluator their manuscript will actually face at the time of submission, such as which model and prompt will be applied to it. The rest of this section explains why such opacity discourages gaming, what it can and cannot achieve, how it might be implemented, and how it can be reconciled with the demand for transparency.

## 3.1 Opacity as an incentive instrument

The idea that deliberate uncertainty can improve incentives has a long history in economics. In multitask settings, where an agent’s work has several dimensions but only some are measured, a transparent reward scheme invites the agent to concentrate effort on the measured dimensions at the expense of the rest (Holmstrom & Milgrom, 1991). Ederer et al. (2018) show that a principal (e.g., an employer) can sometimes do better by keeping the agent uncertain about how the dimensions will be weighted. An agent who does not know which task will count has a reason to perform well on all of them, and balanced effort becomes the best response to the principal’s uncertainty. Lazear (2006) makes a related argument about enforcement and testing: when the questions on an exam are drawn unpredictably from a broad domain, the cheapest way to prepare for the exam is to learn the domain.

Strategic opacity, in short, replaces the question “what does this particular evaluator reward?” with the question “what would a wide range of competent evaluators reward?” In academic publishing, the second question is much closer to scientific merit. Individual evaluators differ in their tastes and blind spots, and a manuscript tuned to one evaluator’s preferences will not necessarily impress another. What a broad range of evaluators reward in common, by contrast, tends to reflect the standards of the field: sound methods, claims commensurate with the evidence, and findings that meaningfully advance existing knowledge.

Peer review already embodies a version of this logic. Reviewers typically remain anonymous, and though many journals allow authors to propose potential reviewers, editors are advised to treat such reviewers’ recommendations with caution, or to balance them with independently chosen reviewers (Bornmann & Daniel, 2010; Schroter et al., 2006). In computer science, randomized reviewer assignment has been proposed as a means of preventing authors and reviewers from steering papers toward sympathetic referees (Jecmen et al., 2020). The rehearsal problem calls for extending the same reasoning from the question of who reviews to the question of what kind of evaluator reviews, now that some evaluators are AI models.

## 3.2 What randomization can and cannot achieve

It is important to recognize that randomizing the evaluator blocks some forms of rehearsal but not others. For analytic purposes, let us treat an AI-generated review as a numerical score (though in practice it may consist mostly of written comments). On this simplifying assumption, an evaluator’s score may be understood as comprising three components: one that reflects scientific merit; a bias common to all evaluators in the pool (e.g., a shared preference for confident claims of novelty); and idiosyncrasies particular to the individual evaluator. An author who knows in advance which evaluator will assess the manuscript can exploit both forms of bias, and can eliminate random variation by querying the evaluator repeatedly. When the evaluator is instead drawn at random from a pool that the author cannot fully reproduce, evaluator-specific idiosyncrasies cease to be exploitable in expectation. Revisions tailored to one model’s peculiarities do not necessarily earn credit from another model, and may even be penalized by it. Only the biases common to the pool therefore remain open to exploitation.

Two implications follow. First, the value of opacity depends on the relative magnitude of idiosyncratic and shared misalignment, and the evidence on this is mixed. L. Li et al. (2026) document systematic stylistic preferences among AI reviewers, which suggests a substantial shared component. Other findings point the other way. AI reviewers appear to be highly sensitive to the prompts they receive (Erturk & Durmaz, 2026), and agreement between models on publication recommendations can be low, at least in some fields (Erdat & Utkan, 2026). There are also reasons to expect the idiosyncratic component to be larger in practice than such studies suggest. Beyond differences between models, evaluator-specific variation can be introduced deliberately: editors can tailor system prompts to their journal’s standards, for instance by instructing evaluators to discount unsupported claims of novelty. Customization of this kind not only increases the idiosyncratic component but can also be used to counteract the very tastes that AI reviewers share.

Second, opacity and alignment are complements rather than substitutes. Randomization can neutralize evaluator-specific idiosyncrasies, but it leaves untouched whatever biases the pool shares, however small that shared component turns out to be. Those biases can be reduced only through improvements in the evaluators themselves and through the continued involvement of human reviewers, whose judgments may be less correlated with those of AI models and with one another.

## 3.3 Sources of opacity

Opacity can be introduced at several points in an AI-assisted review pipeline. None is sufficient alone, but together they can make the evaluator a moving target that is difficult for authors to game.

- **Randomizing the evaluator.** Each submission is assessed by one or more

models drawn at random from a pool that spans several model families and versions. The pool must be diverse enough that model-specific idiosyncrasies are only weakly correlated, since a pool of near-identical models offers little protection. Work on strategic classification provides a formal rationale: when agents can modify their features to obtain a favorable outcome, randomized classifiers can outperform deterministic ones (Braverman & Garg, 2020). Recent evidence suggests that evaluator identity matters a great deal in practice. In a large controlled study of rhetorical rewriting, the reviewing model determined not only the magnitude but also the sign of the score change produced by the same rewrite (M. Li et al., 2026). In this arrangement, each model can be treated as a separate “reviewer” whose report goes to a human editor, who then weighs the reports much as an editor weighs reviews from human referees.

- **Randomizing the prompt and rubric.** Even a fixed model behaves differently under different instructions, personas, and evaluation criteria. LLM outputs can shift markedly under meaning-preserving changes to prompt format, and these sensitivities correlate only weakly across models (Sclar et al., 2024). In peer review specifically, LLM-generated reviews have proved highly sensitive to reviewer instructions (Zhu et al., 2025). Drawing prompts from a large, periodically refreshed family, and varying the emphasis of the rubric across papers, removes the author’s ability to optimize against a single known instruction.

- **Including evaluators that cannot be queried.** Some components of the pool can be models the author cannot access at all: in-house systems, models fine-tuned on a venue’s own review history (cf. Idahl & Ahmadi, 2025), or open-weight models run privately by the venue. Such models are attractive on confidentiality grounds as well, since they keep manuscripts within the institution (Mann et al., 2025). The principle is familiar from machine learning evaluation, where a held-out test set that participants cannot query directly is the standard safeguard against overfitting to a benchmark (Dwork et al., 2015b).

- **Limiting the precision of feedback.** Fine-grained scores make optimization easier than coarse ones, because each query reveals more about how the evaluator responds. Work on adaptive data analysis shows that limiting how much information each query reveals bounds how far an analyst can overfit, regardless of how many queries are made (Dwork et al., 2015a). In machine learning competitions, releasing scores to many decimal places has proved too precise to prevent such overfitting, whereas releasing new scores only when a submission improves by a meaningful margin is far more robust (Blum & Hardt, 2015). Economic analyses of manipulable data reach a similar conclusion: a decision rule that is deliberately less sensitive to the data reduces manipulation and can improve accuracy overall (Frankel & Kartik, 2022). AI reviews that offer substantive comments without numerical scores, as in the AAAI-26 pilot (Biswas et al., 2026), already move in this direction.

- **Keeping human judgment in the mix.** Finally, the uncertainty that human review supplies by accident can be retained by design. When AI reviews are one input among several, and the final judgment rests with human reviewers and editors whose identities and leanings are unknown to the author, gains from rehearsing against the AI component are diluted by components that cannot be rehearsed against. Major computer science venues have already begun to adopt this model, using AI reviews as a supplement to, rather than a substitute for, human judgment (Biswas et al., 2026; Thakkar et al., 2026).

# 4. What now? Objections, alternative approaches, and the future of peer review in the age of AI

Strategic opacity, as developed in this article, is best understood as a design principle, one to be weighed alongside other safeguards as journals and conferences consider incorporating AI into peer review in a systematic way. In what follows, I address several objections to introducing opacity into AI-assisted review, examine alternative responses to the rehearsal problem, and outline an agenda for future theoretical and empirical work.

## 4.1 Objections

The objections I address in this section target opacity specifically, not the use of AI in peer review as such. One might welcome AI-assisted review, or regard it as inevitable, and still doubt that its evaluators should be deliberately randomized and concealed. I consider five objections in turn.

**Opacity adds arbitrariness.** The most immediate objection is that randomizing evaluators makes outcomes depend partly on luck: two identical manuscripts might fare differently depending on which model and prompt they happened to draw. This is a real cost, and Ederer et al. (2018) are explicit that opacity buys better incentives at the price of imposing risk on the agent. Two considerations soften the objection. First, human peer review is already highly variable. When the NeurIPS 2014 program committee had a sample of papers reviewed independently by two committees, the committees disagreed on a large share of accept decisions (Cortes & Lawrence, 2021). Opacity in AI review would not introduce randomness into a system that is currently deterministic; it would preserve a kind of randomness the system already has. Second, the noise added by a single random draw can be reduced by drawing several evaluators per paper and aggregating their judgments, without revealing which evaluators were drawn. The design question is therefore how to trade a small increase in variance against a large reduction in gameability.

**Authors will simply rehearse against everything.** A determined author who cannot know which model will review their paper may rehearse against every widely available model and prompt. This is likely, but it is not a failure of the principle. An author who revises until a manuscript scores well across a broad and unpredictable range of evaluators is optimizing something much closer to robust quality than an author who tunes to a single known system. What survives such broad rehearsal is the bias shared across evaluators (Section 3.2), which opacity cannot remove and which other measures must address. Moreover, private and in-house evaluators in the pool cannot be rehearsed against at all.

**This is security through obscurity.** Critics of opacity in computing often point out that systems relying on hidden mechanisms tend to fail once the mechanism leaks, an objection that is well-founded for designs that conceal *how* evaluation works. The design proposed here conceals something much narrower. The general procedure (which models are eligible, what kinds of prompts and rubrics are used, and how evaluators are drawn) can be made public, and the draws themselves can be disclosed to auditors once decisions are made. What is withheld is only the particular configuration applied to a given manuscript, drawn afresh for each paper and each round of review.

**Rehearsal is just good revision.** Some might argue that revising a manuscript in response to AI feedback is no different from revising it in response to comments from colleagues, and that it often improves the paper. This is a fair point, and nothing in the principle discourages it. Authors remain free to seek AI feedback before submission, and they will have good reason to, since clearer exposition and better-supported claims should be rewarded by any competent evaluator. What opacity removes is the payoff to a narrower activity: tuning a manuscript to the quirks of the specific evaluator that will score it. The distinction mirrors the one in Section 2, between gains that track merit and gains that do not.

**Opacity is costly to run.** Maintaining a diverse pool of models, a large and regularly refreshed library of prompts, and private evaluators requires money and technical capacity that many journals lack. This is a serious practical concern, especially for smaller publishers. Yet the costs need not fall on each venue alone. Publishers, societies, or conference organizers could jointly maintain evaluator pools, much as many publishers today share access to plagiarism-detection services such as Crossref’s Similarity Check. A single, fixed, disclosed AI reviewer may be cheaper to run, but the savings are worth little once its scores can be gamed.

## 4.2 Alternative and complementary responses

Several other responses to the rehearsal problem have been proposed or are implicit in current practice. Table 1 summarizes them and the condition from Section 2 that each targets; most are better seen as complements to opacity (except for “Excluding AI from review altogether”).

| **Response** | **Representative work or practice** | **Condition targeted** | **Main limitation** |
| --- | --- | --- | --- |
| Detecting rehearsed or laundered manuscripts | Detection-based defenses against injected prompts (Zhou et al., 2025); detection of AI-generated text (Popkov & Barrett, 2025) | None directly; reacts after the fact | Revisions that improve presentation are hard to tell apart from legitimate editing |
| Making AI reviewers robust to presentational changes | Adversarial robustness testing before deployment (Baumann et al., 2026; Yang et al., 2026); adversarial training (Mann et al., 2025) | Misalignment | An arms race; robustness to known attacks does not guarantee robustness to new ones |
| Restricting AI to unscored or narrow roles (e.g., checking claims against evidence) | Unscored AI reviews at AAAI-26 (Biswas et al., 2026); claims-and-evidence checks at TMLR (CSPaper, 2026) | Misalignment | Reduces but does not remove influence on decisions; narrows the benefits of AI review |
| Excluding AI from review altogether | Publisher and conference prohibitions (Lin, 2026) | All three | Forgoes the gains in speed and capacity that motivated AI review |
| **Strategic opacity** | This article; cf. randomized reviewer assignment (Jecmen et al., 2020) | Accessibility and reproducibility | Leaves shared biases untouched; adds variance and running costs |

Table 1. Responses to the rehearsal problem, the condition from Section 2 that each targets, and its main limitation.

The most promising of these, in my view, is the restriction of AI to well-defined, verifiable tasks, such as the claims-and-evidence check at TMLR (CSPaper, 2026). Such tasks shrink the gap between score and merit, because there is less room for an evaluator to be swayed by framing when its job is to check whether a stated result follows from a stated analysis. Combined with opacity, which limits what authors can learn about the evaluator, this approach attacks the rehearsal problem from both sides.

## 4.3 The future of AI-assisted review, and directions for research

It is important to emphasize that any assessment of AI reviewers is provisional, because the systems being assessed improve much faster than studies of them can be published. Regarding the quality of AI-generated reviews, recent evidence, though uneven across fields, suggests that frontier models already match or exceed human reviewers on several dimensions. In a large-scale survey of authors and program committee members at AAAI-26, where each paper received one clearly identified AI review, participants found the AI reviews useful and preferred them to human reviews on key dimensions such as technical accuracy and research suggestions (Biswas et al., 2026). In an expert annotation study of reviews of 82 Nature-family papers, 45 domain scientists rated nearly 3,000 individual criticisms from human and AI reviews for correctness, significance, and sufficiency of evidence. On a composite of these measures, a reviewing agent powered by GPT-5.2 scored above each paper’s top-rated human reviewer (Kim et al., 2026). A subsequent comparison of 124 submissions found that reviews generated by a more recent model (Claude Opus-4.8) were better, on every measure the authors could construct, than reviews by well-compensated human experts that editors and authors had judged to be of unusually high quality (King & Worthington, 2026). Commentators have drawn the same conclusion: frontier models can already provide feedback better than that of the average human reviewer (Bloom, 2026; Page, 2026). There is every reason to expect these capabilities to continue improving. Better AI reviewers will carry more weight in decisions, which makes the rehearsal problem more pressing, not less.

Several aspects of the argument call for further work, and three lines of research seem especially promising. The first is empirical and concerns transferability: how much of the score gain obtained by rehearsing against one model persists when the manuscript is evaluated by another model, by the same model under a different prompt, or by human reviewers. High transfer across models would mean that misalignment is largely shared, which would limit what randomization can achieve and shift attention toward alignment. Low transfer would mean that opacity is a powerful defense. Existing studies of rehearsal (Hatzel et al., 2026; Yang et al., 2026) could be extended to answer this question with modest additional effort. A second line of work is theoretical. Models of strategic classification and incentive design (Hardt et al., 2016; Kleinberg & Raghavan, 2020; Ratliff et al., 2019) could be adapted to peer review to characterize the optimal degree of opacity: how diverse a pool must be, how many evaluators should be drawn per paper, and how the answers depend on the correlation of biases across evaluators and on authors’ optimization budgets. Such models could also capture the equity concern raised in Section 2, since opacity may narrow the advantage that well-resourced teams gain from expensive optimization. Third, venues that already use AI review are in a position to run field experiments, for example by randomizing whether a subset of submissions receives a fixed or a randomized AI evaluator and comparing how scores and human assessments evolve across resubmission rounds.

Technical performance, however, is not the only condition for adoption. Peer review also depends on the willingness of researchers to accept its verdicts, and it is far from clear that they will regard AI-generated reviews as legitimate, however good those reviews become (cf. experimental evidence of an AI disclosure penalty: Reif et al., 2025; Schilke & Reimann, 2025). Researchers’ views on the use of generative AI in peer review appear to be increasingly divided (Feetham-Walker et al., 2025). Some of this resistance may fade as the quality of AI reviews becomes harder to dispute; some may reflect a more durable conviction that judgment about research should come from members of the research community. How researchers come to recognize, or refuse to recognize, AI reviews as legitimate is itself an important subject for empirical study.

More broadly, these questions call for what Baumann et al. (2026) describe as a “science of peer review automation”: systematic study of which tasks AI can perform reliably, under what safeguards, and with what effects on authors, reviewers, and the literature. A further set of questions is philosophical. If AI can review papers well, it is natural to ask whether it could also make editorial decisions, and eventually whether a publishing system run largely by machines would still serve the community it is meant to serve. Even commentators broadly favorable to AI-assisted review draw a line here. Bloom (2026), after making the case for AI reviewers, considers and dismisses the idea of replacing human editors with AI, noting that “some ideas are too repugnant to take seriously.”

One justification for this line may rest on responsibility. An editorial decision is not only a judgment about a manuscript but also an act for which someone must answer: to authors who contest it, to readers who rely on it, and to the community whose standards it applies. AI systems cannot take responsibility for a manuscript’s content (Thorp, 2023), and they cannot be held accountable for a decision about it either (cf. Baumann et al., 2026). However good an AI reviewer becomes, the decision it informs may therefore need to rest with someone who can be held responsible for it.

# 5. Conclusions

As AI reviewers move from supplementary to consequential roles in editorial decisions, what authors can learn about them becomes a question of research integrity. I have argued that the most serious threat is not overt manipulation but rehearsal: revising a manuscript against the evaluator that will judge it until its score rises, with no gain in merit. A rehearsed manuscript may carry the stylistic fingerprints of AI rewriting, which detectors such as Pangram can sometimes flag. Such signals, however, cannot distinguish rehearsal from permitted AI-assisted language editing, and they disappear when authors make the revisions by hand in response to AI feedback. Rehearsal therefore cannot be reliably policed after the fact. It can only be made unprofitable by design.

Strategic opacity does this by withholding the one piece of information rehearsal requires: which evaluator, under which instructions, will assess a given manuscript. The general procedure can remain public and open to audit. Opacity is not a complete solution. It leaves shared biases untouched, adds some variance to outcomes, and costs more to run than a single fixed reviewer. It works best alongside narrowly defined, verifiable AI tasks, continued improvement of the evaluators themselves, and human judgment at the point of decision.

For journals, publishers and conferences now drafting AI policies, the practical implication is that transparency should be directed at the procedure, not at the configuration applied to each paper. Well-intentioned calls to publish exact models and prompts would give authors precisely the evaluator they need to rehearse against.

# Declarations

## Ethics and consent to participate

Not applicable. This article does not report research involving human participants, human data or human tissue.

## Consent to publish

Not applicable.

## Availability of data and materials

Data sharing is not applicable to this article as no datasets were generated or analysed during the current study.

## Competing interests

The author declares that he has no competing interests.

## Funding

Ze Hong was supported by Multi-Year Research Grant (MYRG-GRG2025-00115-FSS) from the University of Macau.

## Authors’ contributions

ZH conceived the study, reviewed the literature, and wrote and revised the manuscript. The author read and approved the final manuscript.

## Acknowledgements

Not applicable.

## Authors’ information

Ze Hong is an assistant professor of Sociology at the University of Macau. His research interests include cognitive and evolutionary study of religion and the societal impact of AI.